\pdfoutput=1
\documentclass[conference]{IEEEtran}
\IEEEoverridecommandlockouts
\usepackage{amsmath,amssymb,amsfonts,amsthm}
\usepackage{accents}
\usepackage{algorithm}
\usepackage{algpseudocode}
\usepackage{bbm}
\usepackage{booktabs}
\usepackage{csquotes}
\usepackage{dsfont}
\usepackage{float}
\usepackage{graphicx}
\usepackage{multicol}
\usepackage{placeins}
\usepackage{setspace}
\usepackage[compatibility=false]{caption}
\usepackage{subcaption}
\usepackage{textcomp}
\usepackage{xcolor}

\theoremstyle{definition}
\newtheorem{definition}{Definition}

\theoremstyle{plain}

\newcommand{\Xmat}{\boldsymbol{X}}
\newcommand{\Xwtmat}{\widetilde{\boldsymbol{X}}}
\newcommand{\Identitymat}{\boldsymbol{I}}
\newcommand{\Rmat}{\boldsymbol{R}}
\newcommand{\Dummymat}{\boldsymbol{D}}

\newcommand{\xvec}{\boldsymbol{x}}
\newcommand{\yvec}{\boldsymbol{y}}
\newcommand{\betavec}{\boldsymbol{\beta}}

\newcommand{\rvec}{\boldsymbol{r}}
\newcommand{\corrvec}{\boldsymbol{c}}
\newcommand{\noisevec}{\boldsymbol{\varepsilon}}
\newcommand{\zerovec}{\boldsymbol{0}}

\newcommand{\dummyvec}{\boldsymbol{d}}

\newcommand{\RealNumbers}{\mathbb{R}}

\newcommand{\FDP}{\textrm{FDP}}
\newcommand{\FDR}{\textrm{FDR}}

\newcommand{\TPR}{\textrm{TPR}}

\newcommand{\TRex}{\textit{T-Rex}}
\newcommand{\TLARS}{\textit{T-LARS}}
\newcommand{\TLASSO}{\textit{T-LASSO}}
\newcommand{\TENET}{\textit{T-ENET}}
\newcommand{\TSTEPWISE}{\textit{T-STEPWISE}}
\newcommand{\TOMP}{\textit{T-OMP}}
\newcommand{\TGP}{\textit{T-GP}}
\newcommand{\TACGP}{\textit{T-ACGP}}
\newcommand{\Tmax}{T_\mathrm{max}}

\newcommand{\RTLv}{R_{T,L}(v)}
\newcommand{\CkLT}{C_{k,L}(T)}
\newcommand{\PhiTLj}{\Phi_{T, L}(j)}
\newcommand{\hatFDP}{\widehat{\mathrm{FDP}}}
\newcommand{\hatFDPvtl}{\widehat{\mathrm{FDP}}(v, T, L)}

\newcommand{\innerprod}[2]{\langle #1, #2 \rangle}

\newcommand{\lpnorm}[2]{\left\lVert #2 \right\rVert_{#1}}

\newcommand{\lt}{<}
\newcommand{\gt}{>}

\newcommand{\iid}{\text{i.i.d.}}

\newcommand{\Ibb}{\mathds{1}}

\DeclareMathOperator*{\argmax}{arg\,max}

\algnewcommand{\Var}{\mathrm{Var}}

\newcommand{\Ndist}{\mathcal{N}}

\newcommand{\SNR}{\mathrm{SNR}}

\newcommand{\bigO}{\mathcal{O}}

\newcommand{\eg}{\textit{e.g.}}
\newcommand{\ie}{\textit{i.e.}}
\newcommand{\st}{\textit{s.t.}}
\newcommand{\vs}{\textit{vs.}}

\newcommand{\Sec}{Sec.}

\graphicspath{{src/}}

\usepackage[backend=biber,style=ieee,citestyle=numeric-comp,sorting=none,giveninits=true]{biblatex}
\def\BibTeX{{\rm B\kern-.05em{\sc i\kern-.025em b}\kern-.08em
    T\kern-.1667em\lower.7ex\hbox{E}\kern-.125emX}}

\makeatletter
\def\abx@macro@volume+number{%
  \printfield{volume}%
  \setunit*{\addnbthinspace}%
  \printfield{number}}
\makeatother

\newif\ifarxiv
\arxivtrue
\ifdefined\arXivBuild
  \arxivtrue
\fi
\ifarxiv
  \usepackage{eso-pic}
\newcommand{\printarxivnotice}{%
  \AddToShipoutPictureFG{%
    \AtPageLowerLeft{%
      \put(0,18){%
        \parbox{\paperwidth}{%
          \centering\scriptsize\color{black!75}%
          Authors' accepted manuscript. Published in \emph{Proc.\ 34th European Signal Processing Conference (EUSIPCO 2026)}, pp.~2511--2515, EURASIP, 2026.\\
          ISBN: 978-94-645936-3-1
        }%
      }%
    }%
  }%
}

\fi

\begin{document}
\setstretch{0.9}

\title{
Terminating Greedy Pursuits for High-Dimensional False Discovery Rate Control
\thanks{
\hspace{-1em}%
\rule{0.1\textwidth}{0.1pt}\par\noindent
    The first author is supported by the federal German BMFTR Clusters4Future initiative curATime, within the curAIsig project under grant number 03ZU1202MA.
    The second author is supported by the ERC Starting Grant ScReeningData under grant number 101042407.
}
}

\author{
    \IEEEauthorblockN{Fabian Scheidt, Michael Muma}
    \IEEEauthorblockA{
        \emph{Robust Data Science Group}\\
        \emph{Technische Universität Darmstadt}\\
        64283, Darmstadt, Germany \\
        \{fabian.scheidt, michael.muma\}@tu-darmstadt.de
    }
}
\maketitle

\ifarxiv
  \printarxivnotice
\fi

\begin{abstract} 
\label{sec:Abstract}
The Terminating-Random Experiments (T-Rex) selector offers a robust and scalable framework for high-dimensional variable selection with False Discovery Rate (\FDR) control.
To date, it has been proposed exclusively in conjunction with the equi-angular Terminating LARS (T-LARS) solver.
This work proposes and analyzes the integration of Terminating Greedy Pursuits and reveals that while T-Rex's \FDR-control guarantees are solver-agnostic, practical performance depends on the aggressiveness of the update rule.
We show that hard projection updates of greedy solvers may induce a Noise Burst, an incoherent selection of null and dummy variables over T-Rex's random experiments, leading to a Stagnation phenomenon of its consensus set.
To address this, we propose a Stagnation Detection algorithm that monitors the consensus set and stops the random experiments.
Numerical results demonstrate that this mechanism allows greedy solvers to surpass equi-angular methods in computational efficiency and robustness against dependencies among predictors.
In our experiments, they strictly preserve \FDR\ control in correlated settings where existing solvers fail, and provide higher selection power.
\end{abstract}


\section{Introduction}
\label{sec:Introduction}

Variable selection in high-dimensional regimes (predictors $p \gg n$ samples) is challenging.
Sparse methods without error control risk excessive false positives, rendering them untrustworthy for critical applications, \eg, genomic analysis, drug development, or emergency response \cite{mullard2021half}.
A popular approach to address these issues is controlling the False Discovery Rate (\FDR). The seminal works \cite{benjamini1995control, benjamini2001control} achieved \FDR\ control for low-dimensionality ($n \geq p$) based on p-values.
Over the last decade, this control paradigm was expanded to high-dimensional scenarios with the development of two main frameworks: \emph{Model-X} Knockoffs \cite{candes2018panning} and the \TRex\ selector \cite{machkour2025trex, machkour2025datrex, scheidt2025ctrex}.
The \TRex\ scales to problems with millions of variables and provides proven finite-sample \FDR\ control.
It achieves this using a conservative \FDR\ estimator based on random experiments with observable computer-generated dummy variables that serve as flagged nulls.
Although the \FDR\ control theorem holds for a broad range of forward selection algorithms, the available implementations rely exclusively on the \TLARS\ \cite{TLARSpackage, TRexSelectorpackage}.
However, its \textit{soft} equi-angular updates are sensitive to feature correlations, which can constrain the \TRex\ selector's performance in highly correlated designs.
This work contributes by implementing and analyzing the integration of Greedy Pursuits as terminating solvers into the \TRex\ framework.
To this end, our specific \textit{contributions} are:
(1) We adapt Forward Stepwise Regression (\TSTEPWISE) \cite{efron2004least}, Orthogonal Matching Pursuit (\TOMP), and (Conjugate) Gradient Pursuit (\TGP/\TACGP) \cite{BlumensathT_GradienPursuits} as alternative greedy pursuit solvers.
(2) While their \textit{hard} (approximate) orthogonal projections successfully filter out correlated noise, this aggressiveness induces a \textit{Noise Burst}, an incoherent selection of null and dummy variables leading to a \textit{Stagnation} of the \TRex's consensus set. 
Therefore, we introduce a \textit{Stagnation Detection} algorithm to monitor the selection process and stop it when stagnation is detected.
(3) We demonstrate numerically that stagnation-controlled solvers improve computational efficiency and preserve \FDR\ control in correlated designs where traditional LARS-based methods fail, while providing higher selection power.

\textit{Organization}:
The remainder of the paper is organized as follows.
\Sec\ II briefly recaps the \TRex\ selector.
\Sec\ III outlines the adaptation of Greedy Pursuits for this methodology, analyzes the impact of their update rules compared to equi-angular solvers, and formalizes \textit{Stagnation Detection}.
\Sec\ IV presents numerical results.
\Sec\ V concludes.

\section{The \TRex\ Selector}
\label{sec:TheTRexSelector}

\begin{figure}[t]
    \centering
    \includegraphics[width=\linewidth, height=12em]{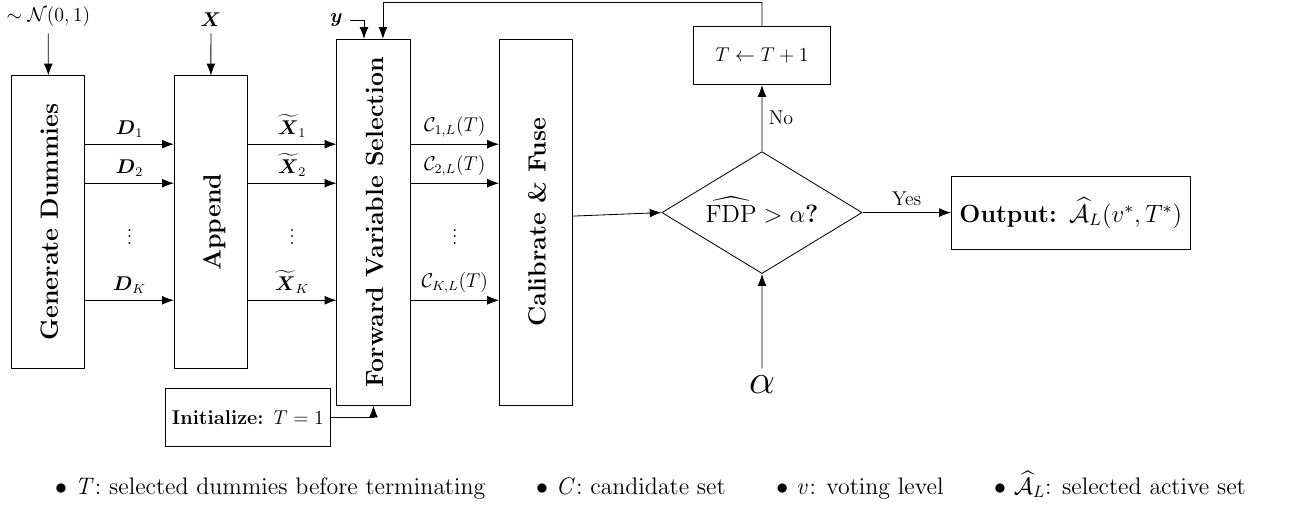}
    \caption{Schematic overview of the \TRex\ selector framework.}
    \label{fig:TRex_scheme}
\end{figure}

The \TRex\ selector \cite{machkour2025trex, machkour2025datrex} controls a user-defined target \FDR\ while maximizing the number of selected variables by aggregating $K$ early-terminated random experiments where real variables compete with pseudo-random dummies for selection.
Its inputs are the predictor matrix $\Xmat \in \RealNumbers^{n \times p}$, the response vector $\yvec \in \RealNumbers^{n}$, and the target \FDR\ level $\alpha \in [0, 1]$.
Fig.~\ref{fig:TRex_scheme} gives a schematic overview. The main steps are:

\emph{Step~1 (Generate Dummies)}: A set of $K \gt 1$ dummy matrices $\{ \Dummymat_{k} = [ \dummyvec_{1} \ldots \dummyvec_{L} ]  \}_{k=1}^{K} $ is drawn from any \iid\ univariate probability distribution with finite mean and variance, \eg, standard normal $ \Ndist(0, 1) $ (see Theorem 2 \cite{machkour2025trex}).\\
\emph{Step~2 (Append Dummies)}: Form set $\{ \Xwtmat_{k} = [ \Xmat, \Dummymat_{k} ] \}_{k=1}^{K}$.\\
\emph{Step~3 (Forward Variable Selection)}: Apply a stepwise forward variable selector to each augmented dataset $\{ ( \Xwtmat_{k}, \yvec ) \}_{k=1}^{K}$ and terminate each experiment independently when a predefined number ($T$) of dummy variables have entered.\\
\emph{Step~4 (Calibrate \& Fuse)}: The outcome of each experiment is a candidate set $\{ \CkLT \}_{k=1}^{K}$. The $T$ dummies are removed, and the relative frequency of each variable $j$ is computed as:
\begin{equation}
    \PhiTLj = \begin{cases}
        \frac{1}{K} \sum_{k=1}^{K} \Ibb_{k}(j, T, L), &T \geq 1 \\
        0, &T = 0
    \end{cases} \, ,
\end{equation}
where the indicator $\Ibb_{k}(j, T, L) = 1$ if variable $j$ is selected in experiment $k$.
Now, a conservative estimate of the False Discovery Proportion (\FDP) is computed and compared against $\alpha$.
If $\widehat{\FDP} \le \alpha$, the dummy count $T$ is incremented ($T \gets T + 1$), and the forward selection continues.
This calibration loop optimizes the triple $(T, L, v)$ such that the \FDR\ is controlled (Theorem 1 in \cite{machkour2025trex}).\\
\emph{Step~5 (Output)}:  The final active set is defined as
\begin{equation}
    \widehat{\mathcal{A}}_{L} = \{ j: \Phi_{T^{*}, L}(j) \gt v^{*} \}\, ,
\end{equation}
with optimal voting level $v^{*}$ and dummy count $T^{*}$ maximizing the number of selected variables (Theorem 3 in \cite{machkour2025trex}).

\section{Terminating Greedy Pursuits and Stagnation Detection}
\label{sec:SolverAndStagnation}

The core contribution of this work concerns \emph{Step~3} in Section \ref{sec:TheTRexSelector}: the forward variable selection of the \TRex\ framework.
Although its \FDR\ control guarantees are not mathematically constrained to a specific forward selection algorithm or even to linear regression, its practical deployment relies exclusively on the equi-angular \TLARS\ solver \cite{TLARSpackage,TRexSelectorpackage}.
To overcome this limitation we analyze the impact of replacing the \TLARS\ with terminating greedy pursuits and evaluate their effect on dummy calibration, \FDR\ control, and statistical power (\TPR).
To establish a baseline, we use the linear model,
\begin{equation}
    \yvec = \Xmat \betavec + \noisevec
    \label{eq:eq_linearmodel}
\end{equation}
with a sparse parameter vector $\betavec \in \RealNumbers^{p}$ of cardinality $\lpnorm{0}{\betavec} = p_{1} \lt p$, and an additive error term $\noisevec \in \RealNumbers^{n}$.

\subsection{Terminating Greedy Pursuits and Path Generator}
\label{sec:TerminatingGreedyPursuits}

Standard greedy pursuit algorithms must be structurally adapted so that they fulfill the theoretical requirements for the \TRex\ framework.
Specifically, we modify these algorithms to support two critical functions:
(1) \textit{\TRex-induced Dummy Control}: Terminating the selection path exactly when the $T$-th dummy variable is selected, without a priori sparsity knowledge (\ie, "looking into the future" of the selection path).
(2) \textit{State Continuity}: Saving, pausing, and resuming the internal solver state, $\mathfrak{S}_t$, seamlessly across the iterations of the random experiments.
With these structural adaptations in place, we distinguish two categories of terminating solvers, differing primarily in their geometric update steps (descent direction and step width).\\
\noindent\textit{Equi-angular Path Solvers (The Baseline)}: This includes \TLARS\ and its variants (\TLASSO, \TENET) \cite{efron2004least, TLARSpackage, zou2005regularization}.
These compute the solution path by moving along the equi-angular bisector of the currently most correlated variables.\\
\noindent\textit{Greedy Directional Pursuit Solvers (Proposed)}: This includes terminating variants for Forward Stepwise Regression (\TSTEPWISE) inspired by \cite{efron2004least}, as well as Orthogonal Matching Pursuit (\TOMP) and Terminating (Conjugate) Gradient Pursuits (\TGP, \TACGP) adapted from \cite{BlumensathT_GradienPursuits}.
Instead of soft, equi-angular steps, these solvers aggressively approximate the solution by minimizing the residual via exact orthogonal projections (\TSTEPWISE, \TOMP) or (conjugate) gradient descents (\TGP, \TACGP).\\
To ensure that observed performance differences between these two families are strictly geometric rather than numerical artifacts, both groups utilize identical max-correlation selection ($\bigO(np)$ per iteration) and are implemented using rank-1 Cholesky factor updates.
This maintains a comparable computational complexity across all methods.
Algorithm \ref{alg:TerminatingForwardSelector} unifies the path generation for both equi-angular and greedy pursuit methods as \textit{Terminating Forward Path Generator} (TFPG).

\begin{algorithm}
\caption{Terminating Forward Path Generator (TFPG)}
\label{alg:TerminatingForwardSelector}
\begin{algorithmic}
    \small
    \State \textbf{Input:} $\Xwtmat$, $\yvec$, $T$ \textbf{and} State $\mathfrak{S}_{in} = \{ \mathcal{C}_{k,L}(t), \widehat{\betavec}, \rvec, t, \Rmat, \boldsymbol{\theta}_{\mathrm{old}} \}$ with active set $\mathcal{C}_{k,L}(t)$, parameter vector $\widehat{\betavec}$, residual $\rvec$, dummy counter $t$, Cholesky factor $\Rmat$, previous gradient direction $\boldsymbol{\theta}_{\mathrm{old}}$.
    \State \textbf{Initialize:}
    \If{\textbf{Cold-Start} ($T = 1$)}
        \State $\mathcal{C}_{k,L}(t) \leftarrow \emptyset$,
               $\widehat{\betavec} \leftarrow \zerovec_{p}$,
               $\rvec \leftarrow \yvec$,
               $t \leftarrow 0$,
               $\Rmat \leftarrow [\ ]$,
               $\boldsymbol{\theta}_{\mathrm{old}} \leftarrow [\ ]$
    \Else \, {\textbf{Warm-Start}}
        \State \textbf{Load} $\{ \mathcal{C}_{k,L}(t), \widehat{\betavec}, \rvec, t, \Rmat, \boldsymbol{\theta}_{\mathrm{old}} \} \leftarrow \mathfrak{S}_{in} $
    \EndIf
    
    \State \textbf{Process:}
    \While{$t < T$}
        \State \textbf{Step 1: Selection (Max Correlation)}
        \State $\corrvec \leftarrow \Xwtmat^\top \rvec$; \quad $j^* \leftarrow \argmax_{j \notin \mathcal{C}_{k,L}(t)} |\corrvec_j|$.
        \State $\mathcal{C}_{k,L}(t) \leftarrow \mathcal{C}_{k,L}(t) \cup \{j^*\}$; \quad Update: $\mathbf{R}$ (rank-1 Cholesky).
        
        \State \textbf{Step 2: Determine Direction and Step}
        \If {\textbf{Equi-angular} Solver (\TLARS, \TLASSO, \TENET) \cite{TLARSpackage}}
            \State $\boldsymbol{u} \leftarrow$ Bisector of equi-correlated atoms.
            \State $\gamma \leftarrow$ Distance to next knot / variable crossing.
        \Else \, \textbf{Greedy Directional Pursuit}
            \State \textbf{Extract Gradient:} $\mathbf{g} \leftarrow \corrvec_{\mathcal{C}_{k,L}(t)}$ on active support.
            \If{Method is \TOMP\,, \TSTEPWISE} 
                \State $\boldsymbol{\theta} \leftarrow \text{Solve}(\mathbf{R}, \mathbf{g})$ for Least Squares update: 
                \State $(\Xwtmat_{\mathcal{C}_{k,L}(t)}^\top \Xwtmat_{\mathcal{C}_{k,L}(t)})^{-1} \mathbf{g}$.
            \ElsIf{Method is \TGP}
                \State $\boldsymbol{\theta} \leftarrow \mathbf{g}$ Steepest Descent.
            \ElsIf{Method is \TACGP}
                \State \textbf{Embed} $\boldsymbol{\theta}_{\mathrm{old}} \leftarrow [\boldsymbol{\theta}_{\mathrm{old}}^\top, 0]^\top$ to match $\mathcal{C}_{k,L}(t)$.
                \State $\boldsymbol{c}_{\mathrm{old}} \leftarrow \Xwtmat_{\mathcal{C}_{k,L}(t)} \boldsymbol{\theta}_{\mathrm{old}}$
                \State $\nu \leftarrow - \frac{\innerprod{\Xwtmat_{\mathcal{C}_{k,L}(t)}^\top \boldsymbol{c}_{\mathrm{old}}}{\mathbf{g}}}{\| \boldsymbol{c}_{\mathrm{old}} \|_2^2}$ conjugate scalar.
                \State $\boldsymbol{\theta} \leftarrow \mathbf{g} + \nu \boldsymbol{\theta}_{\mathrm{old}}$
            \EndIf
            \State $\gamma \leftarrow \frac{\mathbf{g}^\top \boldsymbol{\theta}}{\| \Xwtmat_{\mathcal{C}_{k,L}(t)} \boldsymbol{\theta} \|_2^2}$ to minimize residual energy.
            \State $\boldsymbol{u} \leftarrow \zerovec_p$ where $\boldsymbol{u}_{\mathcal{C}_{k,L}(t)} \leftarrow \boldsymbol{\theta}$ is altered on active support.
            \State $\boldsymbol{\theta}_{\mathrm{old}} \leftarrow \boldsymbol{\theta}$
        \EndIf

       \State \textbf{Step 3: Apply State Update}
        \State $\widehat{\betavec} \leftarrow \widehat{\betavec} + \gamma \boldsymbol{u}$, $\rvec \leftarrow \yvec - \Xwtmat \widehat{\betavec}$, $t \leftarrow | \text{Dummies}(\mathcal{C}_{k,L}(t)) |$
    \EndWhile
    
    \State \textbf{Output:} Updated State: $\mathfrak{S}_{out} \leftarrow \{ \mathcal{C}_{k,L}(t), \widehat{\betavec}, \rvec, t, \Rmat, \boldsymbol{\theta}_{\mathrm{old}} \}$.
\end{algorithmic}
\end{algorithm}

\subsection{Update Strategy and Selection Stagnation}
\label{sec:Stagnation}
While \TRex's \FDR\ control guarantees hold for all considered solvers, the specific selection behavior depends on the solvers' interaction with the data in the random experiments, particularly the competition between dummy and real variables.
We analyze this from two perspectives: the microscopic behavior of a solver's path and the macroscopic effect on the \TRex's consensus set.

\noindent{\textit{Micro-Perspective -- Update Strategy}:}
We interpret the selection process as a discrete state sequence where $S_{t} \in \{ \text{Active}, \text{Null}, \text{Dummy} \}$ denotes the selected variable type at step $t$.
The proposed greedy pursuits utilize orthogonal projections or approximations thereof.
Although effective for recovery of actives, this mechanism becomes destructive when $S_t \in \{ \text{Null}, \text{Dummy} \}$.
Enforcing orthogonality $\innerprod{\rvec}{\xvec_{j}} \approx 0$ irreversibly discards residual energy, triggering \textit{Signal Dilution}, which degrades the residual's signal-to-noise ratio ($\SNR$) and increases the likelihood of subsequent noise selections.
This accelerates once the active pool is exhausted, or prematurely under severe multi-collinearity and low $\SNR$.
This residual $\SNR$ degradation initiates a \textit{Noise Burst}, where the solver selects from the pool of remaining variables comprising both true nulls and random dummies (see Fig.~\ref{fig:noiseburst}).
Projecting the residual against random, independent dummies $\dummyvec_j$ modifies the search direction differently in every experiment.
Subsequent selections of null variables become \textit{incoherent}, suppressing their relative selection frequencies $\Phi_{T,L}(j)$ below the selection threshold.
Thus, while \FDR\ control remains valid, this consecutive noise fitting inflates computational cost without enriching the consensus set, leading to stagnation.

In contrast, \textit{equi-angular} solvers impose a soft constraint $| \innerprod{\rvec}{\xvec_{j}} |=\lambda$.
Since correlations are not zeroed out, the path is steered rather than projected.
As the path progresses and $\lambda$ decreases, a true signal can still enter the equi-correlation set, effectively steering the path along the bisector back towards the signal subspace.
However, this sensitivity allows correlated noise clusters to steer the path, preserving \textit{Noise Coherence} across experiments.
This inflates relative selection frequencies $\Phi_{T,L}(j)$ for specific nulls, and risks \FDR\ violations.

\noindent{\textit{Macro-Perspective -- Consensus Stagnation}:}
At a given termination step $T$, \TRex's optimal objective function $R^{*}(T)$ is the maximum number of selected variables $\RTLv$ achievable across all valid voting levels $v$, subject to the target \FDR\ constraint $\alpha$:
\begin{equation}
    R^{*}(T) = \underset{v \in [0.5, 1)}{\max} \left\{ \RTLv \mid \hatFDPvtl \leq \alpha \right\} \, .
\end{equation}
If no voting threshold satisfies the constraint, then $R^{*}(T) = 0$.
To maximize power, the calibration loop systematically increments the target dummy count $T$ as long as the condition $\hatFDPvtl \leq \alpha$ holds.

While the solver continues to select variables, the hard projection against random dummies modifies the residual's direction differently in each experiment $k$.
Although null variables are fixed, their selection becomes highly incoherent across
the $K$ experiments.
No single null variable accumulates sufficient frequency to cross the optimal voting threshold $\Phi_{T,L}(j) > v^*(T)$, causing the consensus set to remain unchanged.
Because the incoherent noise is effectively filtered out, the $\hatFDPvtl$ estimator evaluated on this static consensus set yields a low value.
Satisfying the loop condition $\hatFDPvtl \leq \alpha$, the estimator fails as a braking mechanism.
Instead, an increment $T \leftarrow T + 1$ follows.
Thus, the objective function $R^{*}(T)$ stagnates, exhibiting local plateaus and exhausting computational resources up to $\Tmax$, even as the candidate sets $\mathcal{C}_{k,L}(T)$ expand with noise variables.
Technically, even shrinkage of marginal true signals is possible if the accumulation of incoherent noise forces the calibrator to raise the voting threshold $v^*(T)$ to maintain strict \FDR\ control.
To exploit this geometric invariance, we propose the following $w$-\textit{Stagnation Detection} rule as an extension to the calibration algorithms of \cite{machkour2025trex}, presented in Algorithm \ref{alg:TRexLoop}.

\begin{definition}[The $w$-\textit{Stagnation Detection} Rule]
Let $w \in \mathbb{N}^{+}$ be a persistence window parameter (proposed $w \in \{3, 5, 7\}$ by a majority vote rationale).
At each iteration $T$, compute the effective consensus set size
\begin{equation}
    R^{*}(T) = |\{j: \Phi_{T,L}(j) \gt v^{*}(T)\}| \, ,
\end{equation}
where $v^{*}(T)$ is the optimal voting threshold satisfying the \FDR\ constraint at step $T$.
The stagnation stopping time $T_{\mathrm{stop}}$ is defined as the first iteration $T \gt w$ where the objective function has failed to strictly improve for $w$ consecutive iterations:
\begin{align}
     T_{\mathrm{stop}} &= \min \{ T \gt w: R^{*}(T - m) \geq R^{*}(T), \\ 
     & \quad \quad \quad \quad \forall m \in \{1,\ldots,w\} \nonumber \} \, .
\end{align}
\end{definition}


\begin{algorithm}[t]
\caption{\TRex\ Calibration with Stagnation Detection}
\label{alg:TRexLoop}
\begin{algorithmic}
    \small
    \State \textbf{Input:} $\Xmat$, $\yvec$, $\alpha \in [0, 1]$, Window $w$, $\tilde{v}=0.75$, $K$, $L_{\max}$, $\Tmax$.
    \State \textbf{Initialize:} $T \leftarrow 1$, $L = p$, $\tau_{stag} \leftarrow 0$, $\mathfrak{S}_k \leftarrow \emptyset$, $k = 1, \ldots, K $.
    \If{Extended calibration (Algorithm 2 from \cite{machkour2025trex})}
        \While{$\hatFDP(\tilde{v}, T=1, L) > \alpha$ \textbf{and} $L \leq L_{\max}$}
        \State \quad $L \leftarrow L + p$
    \EndWhile
    \Else
        \State $L \leftarrow L_{\max}$
    \EndIf
    \State \textbf{Set} $\Delta v = \frac{1}{K}$, $\hatFDP(v = 1 - \Delta v, T, L) = 0$
    \While{$\hatFDP(v = 1 - \Delta v, T, L) \leq \alpha $, $T \le \Tmax$, $\tau_{stag} \lt w$}
        \State \textbf{1. Run Random Experiments ($k=1 \dots K$):}
        \State \quad Run Terminating Forward Path Generator (Algorithm  \ref{alg:TerminatingForwardSelector}):
        \State \quad $(\mathfrak{S}_{k}, \CkLT) \leftarrow \text{TFPG}(\Xwtmat_k, \yvec, T, \mathfrak{S}_{k})$.
        \State \textbf{2. Calibrate:}
        \State \quad Compute $\hatFDP(v, T)$ using all $\CkLT$.
        \State \quad Determine size $R^*(T)$ for target $\alpha$.
        \State \textbf{3. Stagnation Detector:}
        \If{$R^*(T) \le R^*(T-1)$}
            \State \textbf{Stagnation detected:} $\tau_{stag} \leftarrow \tau_{stag} + 1$.
        \Else
            \State \textbf{Information gained reset:} $\tau_{stag} \leftarrow 0$; 
        \EndIf
        \State Update solution based on $R^*(T)$.
        \State \textbf{Increment}: $T \leftarrow T + 1$.
    \EndWhile
    \State \textbf{Solve:} $(v^{*}, T^{*}) \leftarrow \argmax_{v', T'} |\widehat{\mathcal{A}}_{L}(v', T')|$
    \State \st\ $T' \in \{1, \ldots, T - 1\}$, $v' \in \{0.5, 0.5 + \Delta v, \ldots, 1 - \Delta v\}$.
    \State \textbf{Output:} $(v^{*}, T^{*})$ and selected set $\widehat{\mathcal{A}}_{L}(v^{*}, T^{*})$.
\end{algorithmic}
\end{algorithm}

\section{Simulations}
\label{sec:Simulations}

This section evaluates the performance of the \TRex\ selector under the proposed modifications.
We compare greedy pursuits (proposed: \TSTEPWISE, \TOMP, \TGP, \TACGP) against equi-angular solvers (baseline: \TLARS, \TLASSO, \TENET) and assess the impact of the stagnation detection mechanism on calibration loops and statistical performance.
We analyze four performance criteria: \FDR\ control, selection power (\TPR), and the impact on the solvers' selection behavior and computational efficiency in terms of average appended dummy count $L$ and average stopping time $T$.
The analysis covers both \textit{independent} and \textit{dependent} predictor data.

\noindent{\textit{Simulation Setup}:}
We simulate a high-dimensional model according to (\ref{eq:eq_linearmodel}), with $n=300$ and $p=1000$ in line with \cite{machkour2025trex}.
We conduct \textit{ceteris paribus} simulations varying the linear $\SNR = \Var(\Xmat \betavec)/\sigma^{2}$ over the grid $\{0.1, 0.2, \ldots, 2.0, 5.0\}$.
For each grid point and solver configuration, we perform $500$ Monte Carlo trials using $\SNR$-calibrated white \iid\ noise $\noisevec \sim \mathcal{N}(\zerovec, \sigma^{2} \Identitymat)$.
All simulations use a sparse $\betavec$ with cardinality $p_{1} = 10$, where actives are drawn randomly without replacement from $\{1,\ldots,p\}$ per experiment, with fixed coefficients $\beta_{j}=1$.

\noindent{\textit{Algorithm Parameters}:}
The \TRex\ is calibrated with a target \FDR\ $\alpha = 10\%$, $L_{\max}=10p$, $T_{\max}=\lceil n/2 \rceil$, $\tilde{v}=0.75$.
\TENET\ uses $\lambda_{2}=0.1$.
The proposed \textit{Stagnation Detection} is tested with window sizes $w \in \{3, 7\}$ for all solvers unless indicated differently.

\subsection{Independent Predictor Data}
\label{sec:Sim_Independent_Predictors}
\begin{figure}[t]
    \centering
    \setlength{\tabcolsep}{1pt}
    \renewcommand{\arraystretch}{0.5}
    
    \begin{subfigure}[b]{0.49\linewidth}
        \includegraphics[width=\linewidth, height=10.3em]{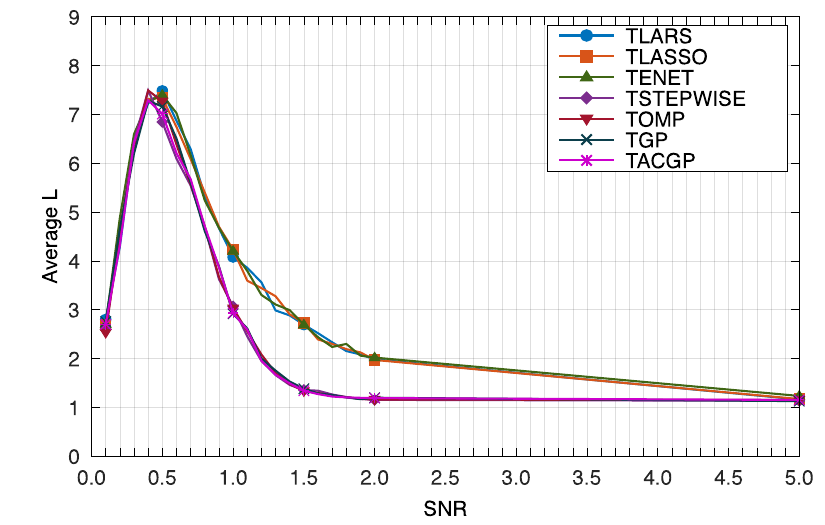}
        \subcaption{\scriptsize Avg. $L$ \vs\ $\SNR$: No Detector.}
    \end{subfigure}\hfill
    \begin{subfigure}[b]{0.49\linewidth}
        \includegraphics[width=\linewidth, height=10.3em]{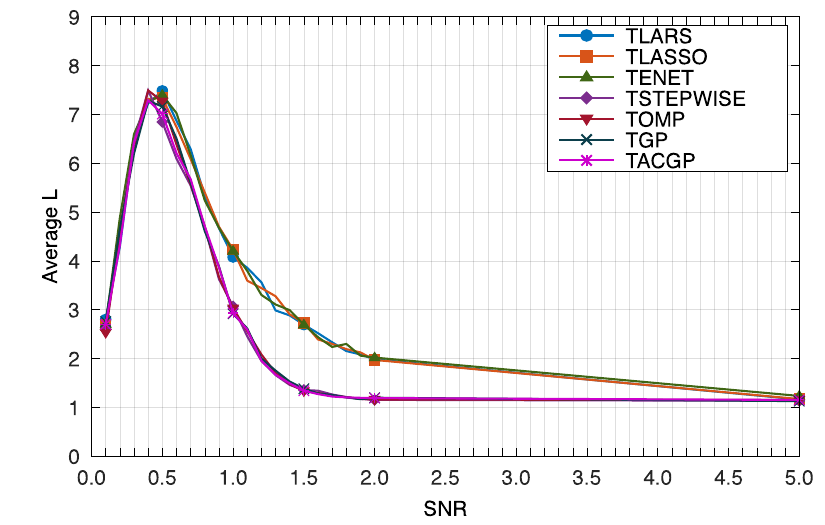}
        \subcaption{\scriptsize Avg. $L$ \vs\ $\SNR$: Detector ($w=7$).}
    \end{subfigure}

    \begin{subfigure}[b]{0.49\linewidth}
        \includegraphics[width=\linewidth, height=10.3em]{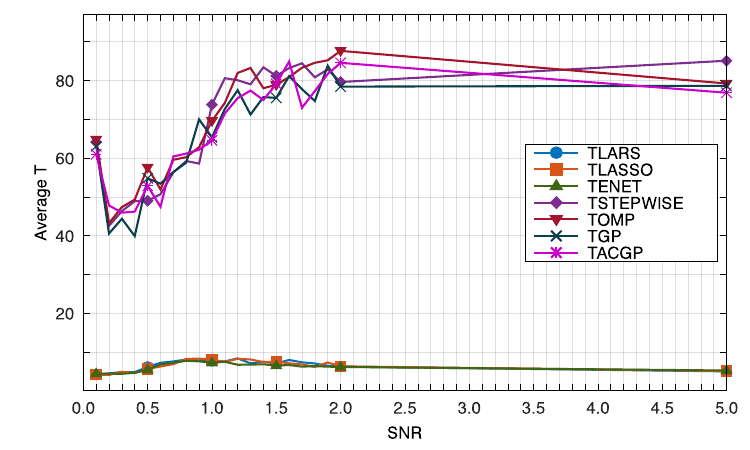}
        \subcaption{\scriptsize Avg. $T$ \vs\ $\SNR$: No Detector.}
        \label{fig:noiseburst}
    \end{subfigure}\hfill
    \begin{subfigure}[b]{0.49\linewidth}
        \includegraphics[width=\linewidth, height=10.3em]{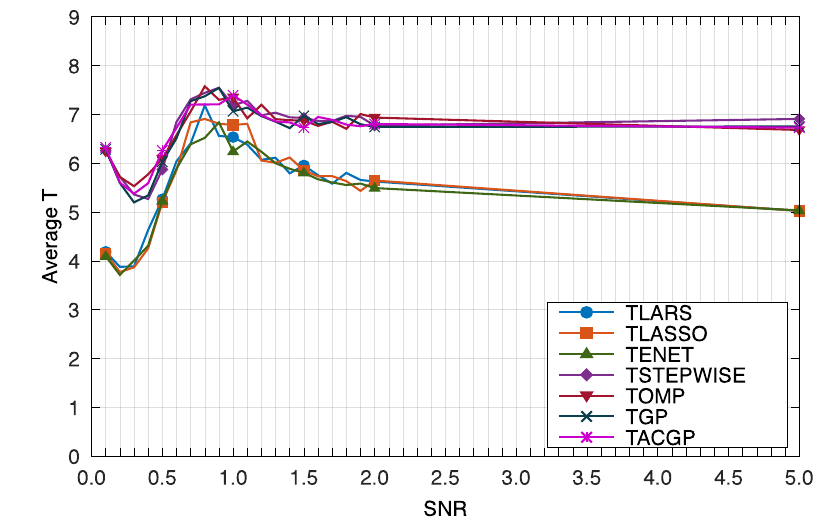}
        \subcaption{\scriptsize Avg. $T$ \vs\ $\SNR$: Detector ($w=7$).}
    \end{subfigure}

    \caption{\small \textit{Performance (Independent Data):} Comparison of calibrated appended dummies $L$ (top) and Stopping Time $T$ (bottom).
    The stagnation detector ($w=7$) significantly reduces the stopping time $T$ for greedy solvers compared to the baseline.}
    \label{fig:Sim_Indep_Efficiency}
\end{figure}

The first scenario considers independent predictor data $\Xmat \sim \mathcal{N}(\zerovec, \Identitymat)$.
To demonstrate the impact of this work, we compare the baseline solvers against the proposed greedy pursuits for no \textit{Stagnation Detection} and for a stagnation window $ w = 7 $.
Fig.~\ref{fig:Sim_Indep_Efficiency} (top) reveals that greedy pursuits perform comparably to equi-angular solvers in terms of average $L$ usage up to $\SNR \approx 0.7$.
Beyond this point, greedy solvers require, on average, one fewer dummy variable until the curves converge again at high signal strengths ($\SNR = 5$).

However, the bottom row of Fig.~\ref{fig:Sim_Indep_Efficiency} highlights the critical necessity of the stagnation detector.
Without detection, greedy pursuits suffer from the \textit{Noise Burst} phenomenon, where the $T$ calibration loop continues out-of-bounds.
While equi-angular solvers naturally terminate at low stopping times ($T \approx 5-8$), untreated greedy solvers exhibit runaway calibration costs, with average $T$ values reaching $40-90$.
Using the \textit{Stagnation Detector} ($w=7$) successfully corrects this behavior, enforcing early termination and aligning the computational cost of greedy solvers with the baseline.

\begin{figure}[t]
    \centering
    \setlength{\tabcolsep}{1pt}
    \renewcommand{\arraystretch}{0.5}
    
    \begin{subfigure}[b]{0.49\linewidth}
        \includegraphics[width=\linewidth, height=10.3em]{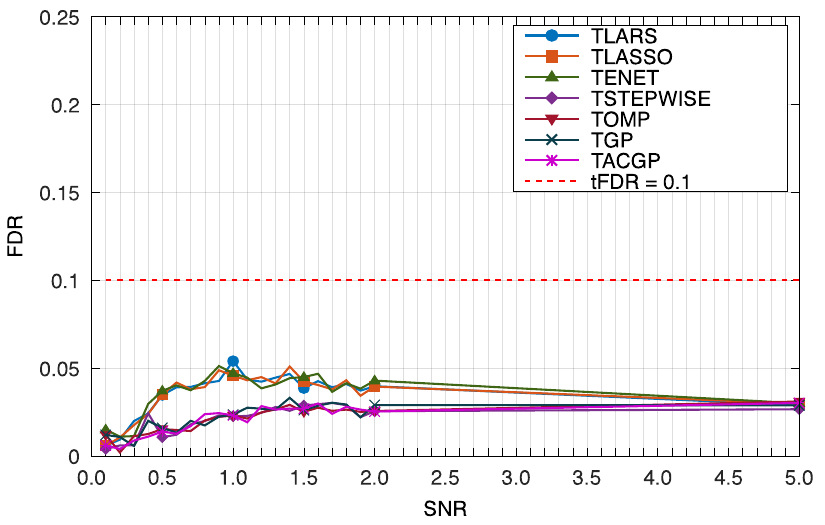}
        \subcaption{\scriptsize \FDR\ \vs\ $\SNR$: No Detector.}
    \end{subfigure}\hfill
    \begin{subfigure}[b]{0.49\linewidth}
        \includegraphics[width=\linewidth, height=10.3em]{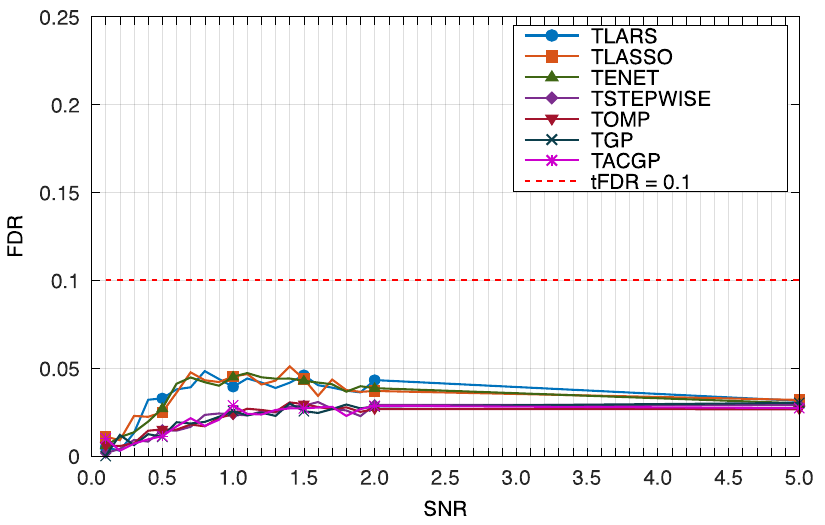}
        \subcaption{\scriptsize \FDR\ \vs\ $\SNR$: Detector ($w=7$).}
    \end{subfigure}

    \begin{subfigure}[b]{0.49\linewidth}
        \includegraphics[width=\linewidth, height=10.3em]{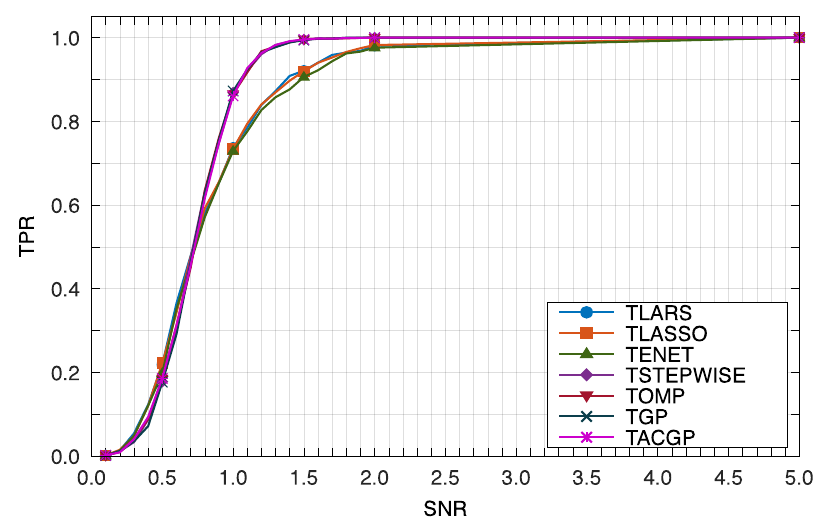}
        \subcaption{\scriptsize \TPR\ \vs\ $\SNR$: No Detector.}
    \end{subfigure}\hfill
    \begin{subfigure}[b]{0.49\linewidth}
        \includegraphics[width=\linewidth, height=10.3em]{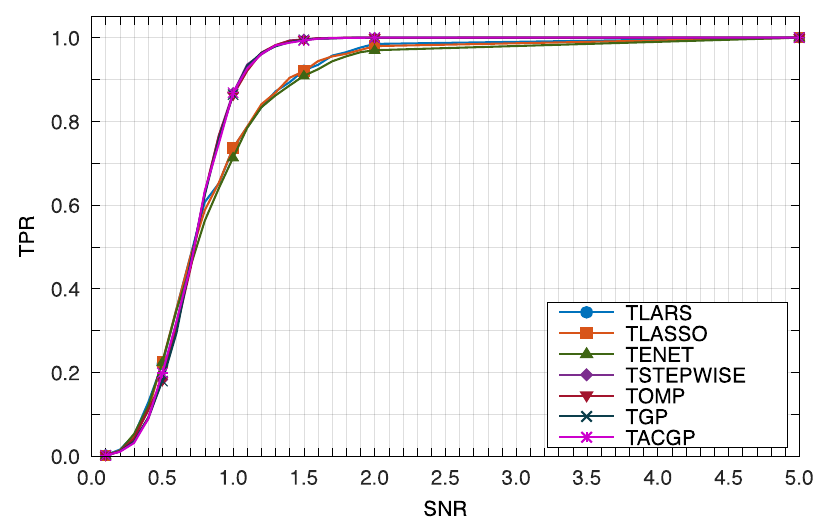}
        \subcaption{\scriptsize \TPR\ \vs\ $\SNR$: Detector ($w=7$).}
    \end{subfigure}

    \caption{\small \textit{Statistical Performance (Independent Data):} \FDR\ control (top) and \TPR\ (bottom). Stagnation Detection ($w=7$) maintains \FDR\ control and achieves higher power than the baseline, ensuring the efficiency gains come at no statistical cost.}
    \label{fig:Sim_Indep_Performance}
\end{figure}

Fig.~\ref{fig:Sim_Indep_Performance} demonstrates that this efficiency gain comes at no statistical cost.
In both scenarios, the \FDR\ is tightly controlled below the target.
The results also indicate that equi-angular solvers tolerate slightly more false positives to achieve higher power at low signal strengths ($\SNR \le 0.7$).
Greedy pursuits, however, maintain competitive statistical power across the entire range.
Notably, the \TPR\ plots reveal a statistical equilibrium at $\SNR \approx 0.7$ and a distinct phase transition around $\SNR \in [0.7, 0.8]$.
Beyond this transition, greedy pursuits begin to Pareto-dominate, achieving equal or higher power with strictly lower computational overhead, while equi-angular solvers become comparatively inefficient.

\subsection{Dependent Predictor Data}
\label{sec:Sim_Dependent_Predictors}
\begin{figure}[t]
    \centering
    \setlength{\tabcolsep}{1pt}
    \renewcommand{\arraystretch}{0.5}
    
    \begin{subfigure}[b]{0.49\linewidth}
        \includegraphics[width=\linewidth, height=10.3em]{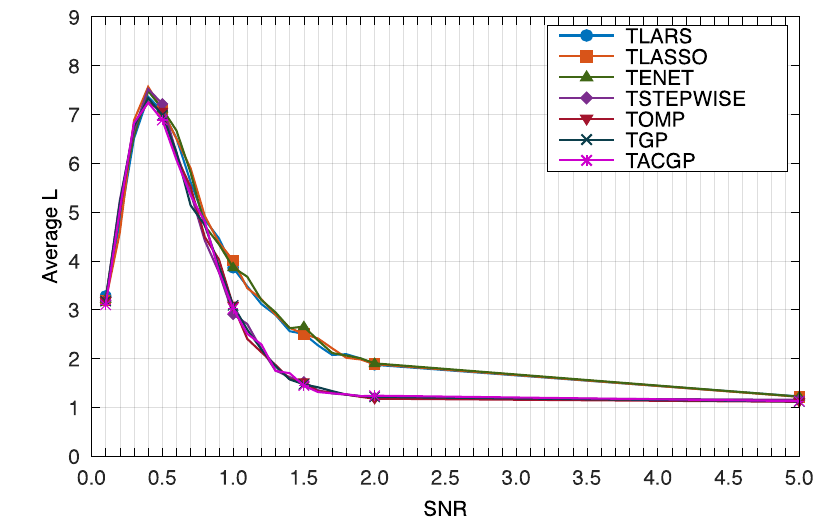}
        \subcaption{\scriptsize Avg. $L$ \vs\ $\SNR$: Detector $w=3$.}
    \end{subfigure}\hfill
    \begin{subfigure}[b]{0.49\linewidth}
        \includegraphics[width=\linewidth, height=10.3em]{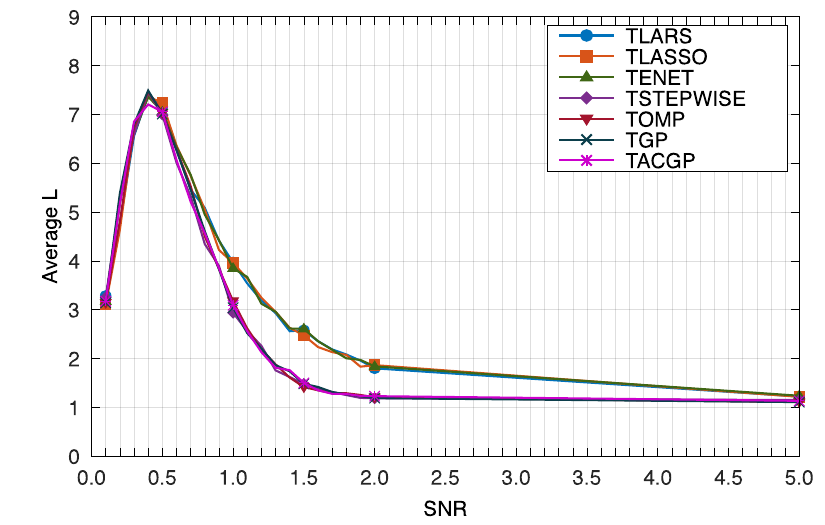}
        \subcaption{\scriptsize Avg. $L$ \vs\ $\SNR$: Detector $w=7$.}
    \end{subfigure}

    \begin{subfigure}[b]{0.49\linewidth}
        \includegraphics[width=\linewidth, height=10.3em]{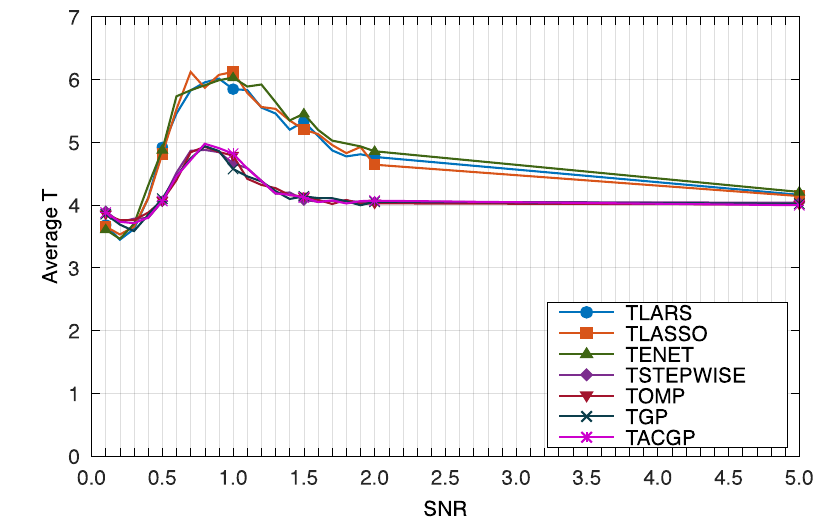}
        \subcaption{\scriptsize Avg. $T$ \vs\ $\SNR$: Detector $w=3$.}
    \end{subfigure}\hfill
    \begin{subfigure}[b]{0.49\linewidth}
        \includegraphics[width=\linewidth, height=10.3em]{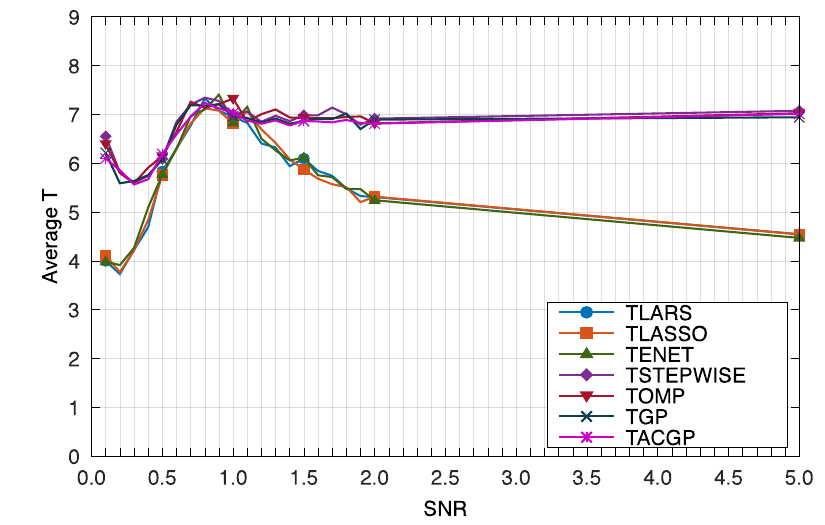}
        \subcaption{\scriptsize Avg. $T$ \vs\ $\SNR$: Detector $w=7$.}
    \end{subfigure}

    \caption{\small \textit{Performance (Dependent Data):} Comparison of appended dummies $L$ (top) and Stopping Time $T$ (bottom) for short ($w=3$) \vs\ long ($w=7$). Both settings achieve early stopping.}
    \label{fig:Sim_Dep_Efficiency}
\end{figure}

The second scenario examines dependent predictors generated via row-wise $\mathrm{AR}(1;\rho=0.6)$ processes, equivalent to drawing $\Xmat$ from $\mathcal{N}(\zerovec, \boldsymbol{\Sigma})$ with $\Sigma_{jl} = 0.6^{|j-l|}$.
Here, we focus on the method's sensitivity to the stagnation window size by comparing $w=3$ and $w=7$.
Regarding \textit{Computational Efficiency}, Fig.~\ref{fig:Sim_Dep_Efficiency} shows a similar pattern in average $L$ performance, with a slight advantage for greedy pursuits.
The average stopping time $T$ now reveals distinct behaviors.
With a short window ($w = 3$), the stopping time often drops below the equi-angular baseline (approaching $T \approx 4$).
This indicates that the detector is highly sensitive and triggers rapidly.
Conversely, with $w = 7$, the robustness of the detector is evident.
The greedy solver curves saturate smoothly around $T = 7$, confirming that the rule is working as intended.

\begin{figure}[t]
    \centering
    \setlength{\tabcolsep}{1pt}
    \renewcommand{\arraystretch}{0.5}
    
    \begin{subfigure}[b]{0.49\linewidth}
        \includegraphics[width=\linewidth, height=10.3em]{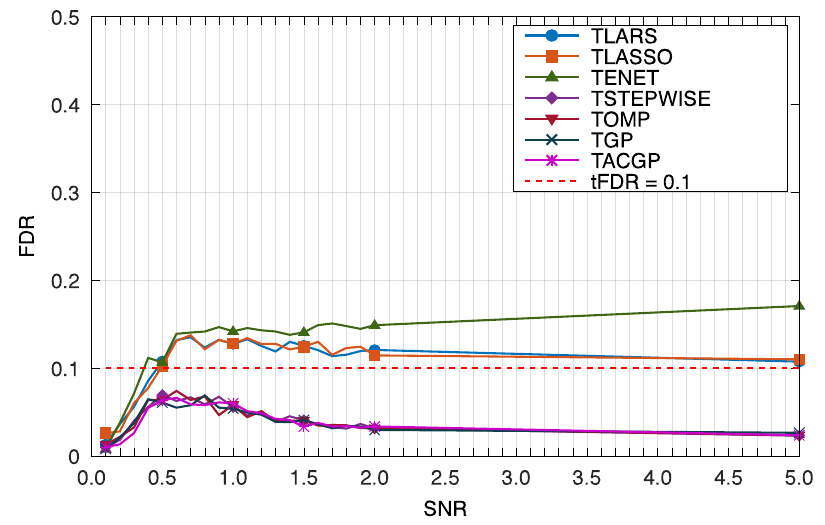}
        \subcaption{\scriptsize \FDR\ \vs\ $\SNR$: Detector $w=3$.}
    \end{subfigure}\hfill
    \begin{subfigure}[b]{0.49\linewidth}
        \includegraphics[width=\linewidth, height=10.3em]{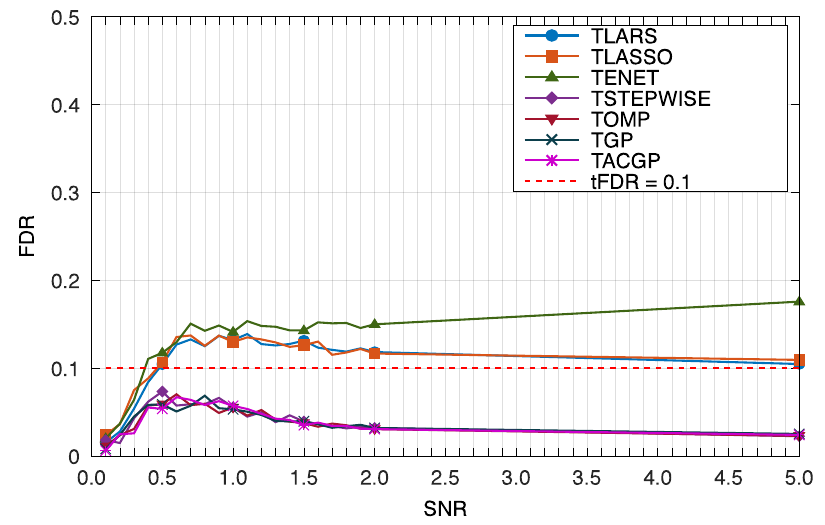}
        \subcaption{\scriptsize \FDR\ \vs\ $\SNR$: Detector $w=7$.}
    \end{subfigure}

    \begin{subfigure}[b]{0.49\linewidth}
        \includegraphics[width=\linewidth, height=10.3em]{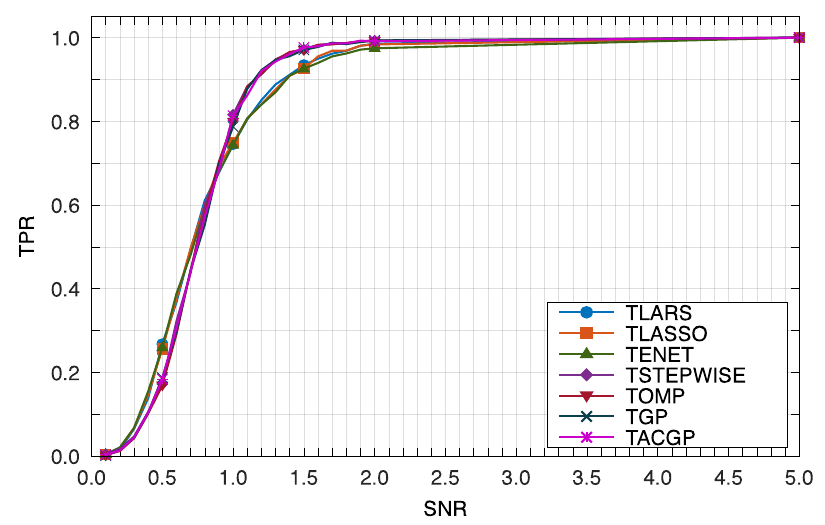}
        \subcaption{\scriptsize \TPR\ \vs\ $\SNR$: Detector $w=3$.}
    \end{subfigure}\hfill
    \begin{subfigure}[b]{0.49\linewidth}
        \includegraphics[width=\linewidth, height=10.3em]{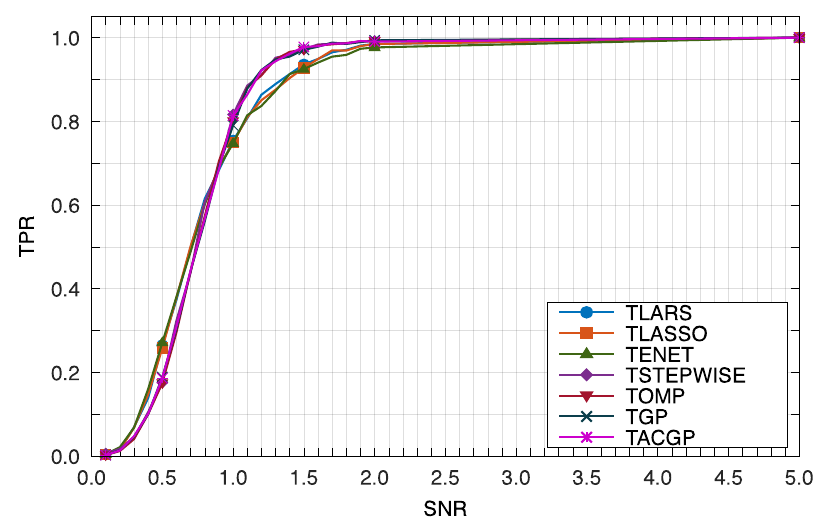}
        \subcaption{\scriptsize \TPR\ \vs\ $\SNR$: Detector $w=7$.}
    \end{subfigure}

    \caption{\small \textit{Statistical Performance (Dependent Data):} \FDR\ control (top) and Power/\TPR\ (bottom). With $w \in \{3, 7\}$, greedy pursuits tightly control the \FDR, while equi-angular methods slightly fail.}
    \label{fig:Sim_Dep_Performance}
\end{figure}

The statistical performance for dependent predictor data according to Fig.~\ref{fig:Sim_Dep_Performance} is slightly different.
Due to the auto-correlation ($\rho = 0.6$), null variables exhibit clustering effects, causing equi-angular solvers (\TLARS, \TLASSO, \TENET) to select them more frequently.
This results in a slight violation of the target \FDR, consistent with the \TRex\ theory in \cite{machkour2025datrex}.
In contrast, greedy solvers maintain \FDR\ control, regardless of the window size.
This confirms that stagnation detection does not compromise statistical rigor even in the considered challenging dependent predictor setting, and the \TPR\ remains competitive. 
The statistical equilibrium shifts slightly to $\SNR \approx 0.8$, and the phase transition is less pronounced than in the independent case.
Below this threshold, equi-angular solvers retain a marginal advantage in power, but at the cost of increased \FDR.

\section{Conclusions}
\label{sec:Conclusions}

We integrated greedy pursuits into the \TRex\ framework and identified the \textit{Noise Burst} phenomenon, where orthogonal projections cause severe calibration inefficiency. 
Linking this microscopic behavior to macroscopic \textit{Consensus Stagnation}, we proposed the $w$-\textit{Stagnation Detection} rule to halt runaway resource consumption. 
Our numerical results confirm that this rule successfully controls computational costs, allowing greedy solvers to Pareto-dominate equi-angular baselines at a linear $\SNR \gtrsim 0.7$. 
\TLARS\ remains the superior choice for conservative exploration in low-$\SNR$ regimes. 
\noindent{\textit{Future Research}} will investigate solver step-widths in more detail, alongside their interplay with dummy generation mechanisms.

\printbibliography

\end{document}